%% file: main.tex
\documentclass{article}
\usepackage{graphicx} 
\usepackage[T1]{fontenc}
\usepackage[latin9]{inputenc}
\usepackage{array}
\usepackage{verbatim}
\usepackage{amsmath}
\usepackage{amssymb}
\usepackage{graphicx}
\usepackage{rotfloat}
\usepackage{setspace}
\usepackage[numbers]{natbib}

\usepackage{tkz-graph}
\usepackage{tikz}
\usepackage{booktabs}
\usepackage{multirow}
\usepackage{tabularx}
\usetikzlibrary{arrows.meta,positioning,fit}
\begin{document}

\title{Calibrated  p-values for Bayesian Hybrid Randomized Control Trials with Historical Control Borrowing: Implications for handling multiple endpoints and error control}
\author{\textsc{David I.\ Ohlssen}$^{1}$\textsuperscript{*}, \textsc{Andrew Bean}$^{1}$, and \textsc{Bj\"{o}rn Bornkamp}$^{2}$}
\date{} 

\maketitle

\begin{center}
$^{\text{1}}$ Novartis Pharmaceuticals Corporation\\
$^{\text{2}}$ Novartis Pharma AG
\end{center}

\begin{abstract}
Bayesian methods that borrow external information are increasingly used to
improve efficiency in clinical trials, particularly through hybrid randomized
designs that incorporate historical data for the control arm while preserving
randomization. A persistent practical challenge is how to integrate a Bayesian
primary analysis with frequentist testing of secondary endpoints under
multiplicity control. We propose a $p$-value--based framework for Bayesian
analyses with informative priors on the placebo component and weakly
informative or non-informative priors for treatment. Two calibrated
constructions are studied: (i) a Box-style prior-predictive $p$-value that
compares the observed treatment statistic to its predictive distribution under
the null implied by the placebo model, and (ii) the Marshall--Spiegelhalter
conflict $p$-value defined as the posterior probability that the treatment
effect does not exceed the placebo effect. The conflict $p$-value aligns
naturally with common Bayesian trial success criteria expressed as posterior
probabilities of benefit. Both $p$-values condition on the external information: that is, they are calibrated under a null hypothesis defined by the Bayesian model, including the informative control prior, rather than under a purely frequentist null. Using directed acyclic graphs, we show how both
approaches generalize to arbitrary Bayesian models, including hierarchical and
longitudinal structures. Through simulation in a longitudinal repeated-measures setting with
staggered follow-up and historical borrowing for placebo, we evaluate null
calibration, dependence on nuisance-parameter sharing, and operating
characteristics relevant to confirmatory use. Since these $p$-values are (approximately) uniformly distributed under this null, they can be combined with frequentist $p$-values in standard gatekeeping procedures across multiple endpoints. Note that with this approach, the resulting testing strategy is still consistent with the Bayesian analysis, as the external control information enters through the agreed prior.
\end{abstract}

\begin{center}
\end{center}

{\footnotesize\textsuperscript{*}Correspondence to: David Ohlssen, Advanced Quantitative Science, Novartis Pharmaceuticals, One Health Plaza, East
Hanover, NJ 07936. E-mail: david.ohlssen@novartis.com\par}

\section{Introduction}

\subsection{Background} 
The ICH E9 guideline \citep{ICH_E9_1998} defines Bayesian methods as "... \textit{Approaches to data analysis that provide a posterior probability distribution for some parameter (e.g., treatment effect), derived from the observed data and a prior probability distribution for the parameter. The posterior distribution is then used as the basis for statistical inference}..." Bayesian analyses use Bayes' theorem to combine information in the observed data with a prior distribution. The prior may represent information external to the current study (e.g., previous trials, real--world data, or evidence syntheses), but it may also be used more broadly to encode a stance of general uncertainty about model parameters through weakly informative or reference prior choices. 

This paper focuses on Bayesian methods that use priors informed by data external to the randomized clinical trial, an area that has been studied extensively. Prominent approaches include power priors, commensurate priors, and meta-analytic-predictive (MAP) priors, which enable partial borrowing while allowing the data to down-weight external information in the presence of heterogeneity or prior-data conflict \citep{Neuenschwander2011HistoricalToPriors,Neuenschwander2010SummarizingHistoricalControls,Hobbs2011CommensuratePower,Ibrahim2015PowerPrior}. More recent work has focused on robust extensions of these frameworks, such as robust MAP priors, to protect against unexpected discrepancies between historical and current data \citep{Schmidli2014RobustMAP,NeuenschwanderSchmidli2020UseHistoricalData,Weber2021RToolsMAP}. Such approaches have been successfully used for primary analyses in early-phase proof-of-concept and dose-finding settings \citep{Neuenschwander2008PhaseICancer,FischEtAl2015,Fleischer2022BayesianMCPMod}, and in confirmatory settings where the available evidence base is necessarily limited, such as rare diseases or pediatrics \citep{Schmidli2020ExternalControls,ICH2022E11A}. Of particular relevance are hybrid randomized designs, in which a study remains randomized but external information is incorporated through an informative prior for the control group (placebo or standard-of-care), while the treatment group is analyzed using a weakly informative or non-informative prior. These designs aim to increase efficiency while preserving the internal validity benefits of randomization for the treatment comparison.

Recent regulatory developments have further clarified expectations for the use of external-data priors in confirmatory settings. The FDA draft guidance on Bayesian approaches \citep{FDA_Bayesian_Draft_2026} emphasizes that borrowing should be strongly justified in terms of reliability and relevance, with transparent, pre-specified rules to identify and include external evidence (e.g., prior trials, PK/PD, real-world data) and to prevent selective inclusion of favorable studies. It also highlights the need to characterize prior influence, ensure the prospective trial data remain sufficient for benefit--risk assessment, agreeing on the prior distribution with regulators before trial start and to plan sensitivity analyses and evaluations of prior--data conflict. 

\subsection{Motivation for our work and main contribution}\label{sec:motivation}

This work is motivated by a Phase-3 pivotal trial in a rare neuro-degenerative disease. A hybrid-control design was implemented in order to reduce patient exposure to placebo and increase trial efficiency, especially speed with which confirmatory evidence can be generated. The internal placebo arm was planned to be augmented by data from a trial-eligible cohort of patients within a disease registry. The augmentation was enacted through Bayesian analysis of key endpoints using Mixed Models for Repeated Measures (MMRM), adopting robust MAP priors \cite{Schmidli2014RobustMAP} for placebo outcomes at the primary analysis time-point. While the Bayesian borrowing approach focused on analysis of the primary endpoint, the multiple additional endpoints were of interest for significance testing as additional key secondary trial objectives.

In cases with multiple endpoints being evaluated in significance testing, health authorities recommend to use multiple test strategies to adequately address multiplicity concerns across endpoints \cite{FDA2022MultipleEndpoints, EMA2017Multiplicity}. The most commonly used multiple testing procedures are based on the univariate p-values underlying each hypothesis and endpoint (see the Appendix of the FDA Multiple Endpoints guidance for a comprehensive overview \cite{FDA2022MultipleEndpoints}).

In the context of Bayesian hybrid control designs more generally, this situation arises commonly. Not only in the setting where a Bayesian analysis using external data may only be used for the primary endpoint, but not for secondary endpoints. But also in a setting where external data may be available for a secondary endpoint while the primary endpoint is analyzed using standard frequentist methods.

The aim of this paper is to propose an approach for embedding Bayesian analyses in the context of established multiple test approaches for dealing with multiple endpoints, in a way that is interpretable from both a frequentist and a Bayesian perspective.

For this purpose we propose to utilize $p$-values originally advocated in the context of Bayesian model-checking. For example, Box \cite{Box1980} proposed calculating the prior predictive distribution for the observable data and then assessing whether the actually observed data are extreme under this distribution (Box's predictive $p$-value). Under the hypothesis that the model and prior are correct, this prior predictive p-value is uniformly distributed on $[0,1]$, thus fulfilling a key property of a valid $p$-value. To test the null hypothesis of interest in clinical trials, namely, that there is no treatment effect, one can fit a Bayesian model to the control arm data incorporating external control information. Then use the fitted model to generate a predictive distribution for the observable data on the treatment arm, and assess how extreme the observed treatment arm data are under this distribution by calculating Box predictive $p$-value. A low p-value indicates that the observed treatment data are not compatible with the null model and the control-arm data, indicating a non-zero treatment effect. In the next section we also review the conflict $p$-value introduced by \cite{MarshallSpiegelhalter2007}, which for the null hypothesis of interest leads to decision rules more familiar in Bayesian hybrid designs.

The difference between these Bayesian $p$-values and traditional frequentist $p$-values is that they condition on a fully specified Bayesian model including (possibly informative) priors to quantify the surprise/$p$-value, whereas a frequentist procedure would not make assumptions on the values for nuisance parameters. We believe such conditioning is appropriate when the use of a Bayesian model with informative priors has been agreed upon. From a Bayesian perspective some have criticized these Bayesian $p$-values for violating the likelihood principle, as they depend on unrealized data (see Chapter 8 in \cite{ohagan2004kendall}). We consider them a pragmatic tool for bridging to frequentist inference in the multiple-endpoints setting: they retain the interpretation of a $p$-value while fully utilizing the assumed prior distribution.

This development is related to recent work on Bayesian operating characteristics beyond classical type I error \citep{Best2024BeyondTypeI}. It also uses arguments closely related to simulation-based calibration (SBC), in which draws from a fully specified Bayesian model are used to validate the calibration of posterior summaries and computational procedures \citep{TaltsEtAl2018SBC,CookGelmanRubin2006}. Here, analogous simulation-based reasoning is used to justify and study the calibration of Bayesian-derived $p$-values under the model-defined null, thereby supporting their use in frequentist-style decision frameworks such as multiplicity control.

The remainder of the paper is structured as follows. Section~2 describes the methods, in particular the Box predictive $p$-value and the conflict $p$-value, and how they relate to hybrid randomized designs with external-information priors for the control arm. Section~3 provides an illustrative example from a randomized trial in a degenerative disease with a longitudinal outcome; In Section~4, based on the illustrative example, simulations are used to compare predictive and conflict $p$-values and to confirm their expected theoretical properties. Finally, Section~5 discusses connections with the broader literature on error control and Bayesian model calibration, and considers practical issues such as the role of design and analysis priors when evaluating Bayesian designs, as well as special cases (e.g., rare events) where a predictive $p$-value approach may be preferred to the conflict $p$-value.

\section{Methods}

\subsection{Hybrid randomized designs with historical borrowing for placebo}

Consider a two-arm randomized trial with outcomes $Y_{P}$ (placebo) and
$Y_{T}$ (treatment), and arm-specific parameters $\theta_P$ and $\theta_T$
(e.g., means). A \emph{hybrid randomized design} borrows historical information
for the placebo arm, while using a non-informative (or weakly informative)
prior for the treatment arm.

\paragraph{Likelihood (current trial).}
Assume independent sampling across arms conditional on $(\theta_P,\theta_T)$:
\[
Y_P \mid \theta_P \sim p(\,\cdot \mid \theta_P),
\qquad
Y_T \mid \theta_T \sim p(\,\cdot \mid \theta_T).
\]

\paragraph{Prior specification.}
Let $\pi_P(\theta_P \mid \text{historical})$ denote an informative prior for
$\theta_P$ constructed from historical placebo/control data (e.g., via a power
prior, commensurate prior, MAP prior, or a robust mixture prior). For the
treatment arm, let $\pi_T(\theta_T)$ be non-informative or weakly informative:
\[
\theta_P \sim \pi_P(\theta_P \mid \text{historical}),
\qquad
\theta_T \sim \pi_T(\theta_T).
\]

\paragraph{Fitting the placebo model (historical borrowing + current placebo data).}
The placebo posterior based on the informative prior and the current placebo
data is
\[
\pi(\theta_P \mid Y_P)
\ \propto\
p(Y_P \mid \theta_P)\,\pi_P(\theta_P \mid \text{historical}).
\]

\subsection{Null model and Box predictive  $p$-value}

To define a reference distribution under the null of no treatment effect, set
\[
H_0:\ \theta_T = \theta_P.
\]
Under $H_0$, the predictive distribution of a treatment-arm summary statistic
(e.g., the treatment mean $\bar{Y}_T$) conditional on the historical and current placebo data is
\[
p\!\left(\bar{Y}_T^{\mathrm{rep}} \mid Y_P, H_0\right)
=
\int p\!\left(\bar{Y}_T^{\mathrm{rep}} \mid \theta_P, H_0\right)\,
\pi(\theta_P \mid Y_P)\,d\theta_P.
\]
Equivalently, one may simulate from this distribution by drawing
$\theta_P^{(m)} \sim \pi(\theta_P \mid Y_P)$ and then drawing
$\bar{Y}_T^{\mathrm{rep},(m)} \sim p(\bar{Y}_T \mid \theta_P^{(m)}, H_0)$.

\paragraph{Box-style predictive $p$-value.}
Let $T(\cdot)$ be a test statistic measuring departure from $H_0$; for example,
$T(Y_T)=\bar{Y}_T$ when larger values favor treatment. A one-sided predictive
$p$-value is
\[
p_{\mathrm{ppp}}
=
\Pr\!\left(
T\!\left(Y_T^{\mathrm{rep}}\right)
\ge
T\!\left(Y_T^{\mathrm{obs}}\right)
\ \middle|\ 
Y_P, H_0
\right),
\qquad
Y_T^{\mathrm{rep}} \sim p(\cdot \mid Y_P, H_0).
\]
A Monte Carlo approximation based on $M$ replicates is
\[
\hat p_{\mathrm{ppp}}
=
\frac{1}{M}\sum_{m=1}^M
\mathbf{1}\!\left\{
T\!\left(Y_T^{\mathrm{rep},(m)}\right)
\ge
T\!\left(Y_T^{\mathrm{obs}}\right)
\right\}.
\]
A two-sided version may be defined as
\[
p_{\mathrm{ppp,2s}} = 2\min\left\{p_{\mathrm{ppp}},\,1-p_{\mathrm{ppp}}\right\}.
\]

\paragraph{Relationship to Box (1980).}
We note that Box \citep{Box1980} defines a more general prior-predictive check
based on the marginal likelihood under the full prior specification. The
construction above is a special case in which the check is restricted to a
one-sided tail-area comparison of a treatment-arm statistic against its
predictive distribution under the placebo-informed null; see Box~(1980,
Section~4) for the general formulation. We refer to $p_{\mathrm{ppp}}$ as the
\emph{Box predictive $p$-value} throughout.

\paragraph{Calibration under the null.}
Conditional on $Y_P$ and under $H_0$, the observed treatment data
$Y_T^{\mathrm{obs}}$ and the replicate data $Y_T^{\mathrm{rep}}$ are
exchangeable draws from the same predictive distribution
$p(\cdot \mid Y_P,H_0)$. For continuous test statistics $T$, this implies that
$p_{\mathrm{ppp}}$ is Uniform$(0,1)$ under $H_0$ (with the usual caveat that
discreteness can induce conservatism unless randomization is used).

\subsection{Conflict $p$-values}\label{sec:conflict}

The concept of a conflict $p$-value originates from work on diagnostics for
general Bayesian models. Specifically, \citep{MarshallSpiegelhalter2007} proposed a simulation-based approach for
identifying outlying nodes in Bayesian hierarchical models. Their key idea is to
treat each unit (e.g., a hospital, study, or treatment group) as a node in a
hierarchical structure and ask whether its observed data are consistent with the
predictive distribution implied by the remaining nodes in the model. For each
node, the observed data are compared against a cross-validatory predictive
distribution obtained by conditioning on all other data in the hierarchy; the
resulting tail-area probability is the conflict $p$-value. A small value signals
that the node's data are discrepant from what the rest of the model would
predict---essentially a form of Bayesian leave-one-out outlier detection. This
approach is fully general and applies to any Bayesian hierarchical model, not
only to clinical trial settings.

By introducing the concept of \emph{node splitting}, \citep{PresanisEtAl2013} extended conflict $p$-values to arbitrary
Bayesian models represented as directed acyclic graphs (DAGs). In a DAG, a
parameter node may receive information from multiple parent or child nodes. To
test whether these different sources of information are in agreement, the node
is ``split'' into separate copies---one informed by each source---and the
resulting posterior distributions are compared. A significant discrepancy
between the split copies indicates conflict: the sources of evidence are
inconsistent with the assumption that they inform a common parameter. This
node-splitting methodology provides a principled and general-purpose tool for
model criticism in complex Bayesian models, including evidence synthesis networks
where multiple data sources contribute information about shared parameters.

The node-splitting framework maps naturally onto the clinical trial setting for
testing treatment effects. Under the null hypothesis of no treatment effect, the
treatment and control arms share a common response parameter~$\theta$; in DAG
terms this is a single node informed by data from both arms. The conflict
$p$-value effectively \emph{splits} this shared node into arm-specific
parameters $\theta_T$ and $\theta_P$, and then asks whether the data from the
two arms are consistent with a common value---that is, whether the treatment-arm
data are surprising relative to what the placebo-informed model would predict
under the null. A small conflict $p$-value indicates that the split reveals a
discrepancy, providing evidence that the treatment arm behaves differently from
control. In this way, a diagnostic originally developed for general Bayesian
model checking becomes a natural and interpretable test of the treatment effect
in hybrid randomized designs with historical borrowing.

More formally, the conflict $p$-value approach fits a single model to the randomized trial data in which the control component is assigned an informative prior and the treatment component a non-informative prior, and then evaluates the posterior evidence that the treatment effect does not exceed the placebo effect. The posterior under this final model is then \[ \pi(\theta_P,\theta_T \mid Y_P,Y_T) \propto p(Y_P \mid \theta_P)\,p(Y_T \mid \theta_T)\, \pi_P(\theta_P \mid \text{historical})\,\pi_T(\theta_T). \]

\paragraph{Posterior contrast and the conflict $p$-value.}
Define the treatment--placebo contrast
\[
\Delta = \theta_T - \theta_P.
\]

The conflict $p$-value for a one-sided assessment of benefit is defined as the
posterior probability that the contrast is non-positive,
\[
p_{\mathrm{conflict}}
=
\Pr\!\left(\Delta \le 0 \mid Y_P,Y_T\right)
=
\Pr\!\left(\theta_T - \theta_P \le 0 \mid Y_P,Y_T\right).
\]
Small values of $p_{\mathrm{conflict}}$ indicate posterior evidence that the
treatment effect exceeds the placebo effect.

\paragraph{Why a posterior probability can serve as a $p$-value.}
Although $p_{\mathrm{conflict}}$ is formally a posterior probability, it can be
interpreted as an approximation to a cross-validatory predictive $p$-value.
Marshall and Spiegelhalter \citep{MarshallSpiegelhalter2007} show that, in
hierarchical models, the posterior tail probability for a node-specific parameter
approximates the tail probability of the observed data under the leave-one-out
predictive distribution obtained by omitting that node. In the present two-arm
hybrid borrowing setting, the treatment arm plays the role of the ``left-out''
node: its data are compared against the predictive distribution implied by the
placebo model (informative prior combined with the placebo-arm likelihood). Under
the null hypothesis $H_0\colon \theta_T = \theta_P$, this cross-validatory
interpretation implies that $p_{\mathrm{conflict}}$ inherits the calibration
properties of a classical $p$-value---that is, it is approximately
Uniform$(0,1)$ under $H_0$---a property confirmed by our simulations in
Section~4.

\paragraph{Relationship to predictive checks.}
The conflict $p$-value is closely related to a predictive tail-area probability
based on the posterior for the placebo effect. Under the null
$H_0:\theta_T=\theta_P$, the posterior for $\theta_P$ (informed by historical
data and the current placebo arm) induces a corresponding predictive
distribution for the treatment-arm statistic. Comparing the observed treatment
summary to this predictive distribution yields the Box predictive
tail probability discussed in the previous section. In this hybrid borrowing
setting, the conflict $p$-value can therefore be viewed as a posterior analog of
the corresponding one-sided predictive $p$-value. When a non-informative (flat) prior is placed on $\theta_T$,  an exact equivalence can be shown in the case of normal likelihood with known variance. 
A complete algebraic derivation of this equivalence is given in Appendix~A.

\subsection{Generalization and practical implications in Bayesian graphical models}

\begin{figure}[!ht]
\centering

\begin{tikzpicture}[
  >=Latex,
  circ/.style={circle,draw,minimum size=10mm,inner sep=1pt},
  dcirc/.style={circle,draw,double,minimum size=10mm,inner sep=1pt},
  sq/.style={rectangle,draw,minimum height=9mm,minimum width=12mm,inner sep=2pt},
  dsq/.style={rectangle,draw,double,minimum height=9mm,minimum width=12mm,inner sep=2pt}
]

\node at (-3.1,3.6) {(a)};

\node[sq]  (YTobs) at (-2.2,0.4) {$Y_T$};
\node[dsq] (TTobs) at (-2.2,-1.2) {$T_T^{\mathrm{obs}}$};
\draw[->,double] (YTobs) -- (TTobs);

\node[circ] (ThetaP) at (0,3.6) {$\Theta_P$};
\node[circ] (thetaP) at (0,2.0) {$\Theta_P$};
\node[sq]   (YP)     at (0,0.4) {$Y_P$};
\node[circ] (sigma)  at (0,-1.2) {$\sigma$};

\draw[->] (ThetaP) -- (thetaP);
\draw[->] (thetaP) -- (YP);
\draw[->] (sigma) -- (YP);

\node[circ]  (thetaTrep) at (2.2,2.0) {$\theta_T^{\mathrm{rep}}$};
\node[circ]  (YTrep)     at (2.2,0.4) {$Y_T^{\mathrm{rep}}$};
\node[dcirc] (TTrep)     at (2.2,-1.2) {$T_T^{\mathrm{rep}}$};

\draw[->] (thetaP) -- (thetaTrep);
\draw[->] (thetaTrep) -- (YTrep);
\draw[->] (YTrep) -- (TTrep);

\end{tikzpicture}

\vspace{6mm}

\begin{tikzpicture}[
  >=Latex,
  circ/.style={circle,draw,minimum size=10mm,inner sep=1pt},
  dcirc/.style={circle,draw,double,minimum size=10mm,inner sep=1pt},
  sq/.style={rectangle,draw,minimum height=9mm,minimum width=12mm,inner sep=2pt}
]

\node at (-3.1,3.6) {(b)};

\node[circ]  (ThetaT) at (-2.2,3.6) {$\Theta_T$};
\node[dcirc] (thetaT) at (-2.2,2.0) {$\theta_T$};
\node[sq]    (YT)     at (-2.2,0.4) {$Y_T$};

\draw[->] (ThetaT) -- (thetaT);
\draw[->] (thetaT) -- (YT);

\node[circ] (ThetaP) at (0,3.6) {$\Theta_P$};
\node[circ] (thetaP) at (0,2.0) {$\theta_P$};
\node[sq]   (YP)     at (0,0.4) {$Y_P$};
\node[circ] (sigma)  at (0,-1.2) {$\sigma$};

\draw[->] (ThetaP) -- (thetaP);
\draw[->] (thetaP) -- (YP);

\draw[->] (sigma) -- (YP);
\draw[->] (sigma) -- (YT);

\node[dcirc] (thetaTrep) at (2.2,2.0) {$\theta_T^{\mathrm{rep}}$};
\draw[->] (thetaP) -- (thetaTrep);

\end{tikzpicture}

\caption{Directed acyclic graphs for (a) the Box predictive $p$-value construction and (b) the conflict $p$-value construction. The double ringed nodes represent quantities to be compared in order to compare treatment with control under the null.}
\label{fig:ppp_conflict_dags}
\end{figure}
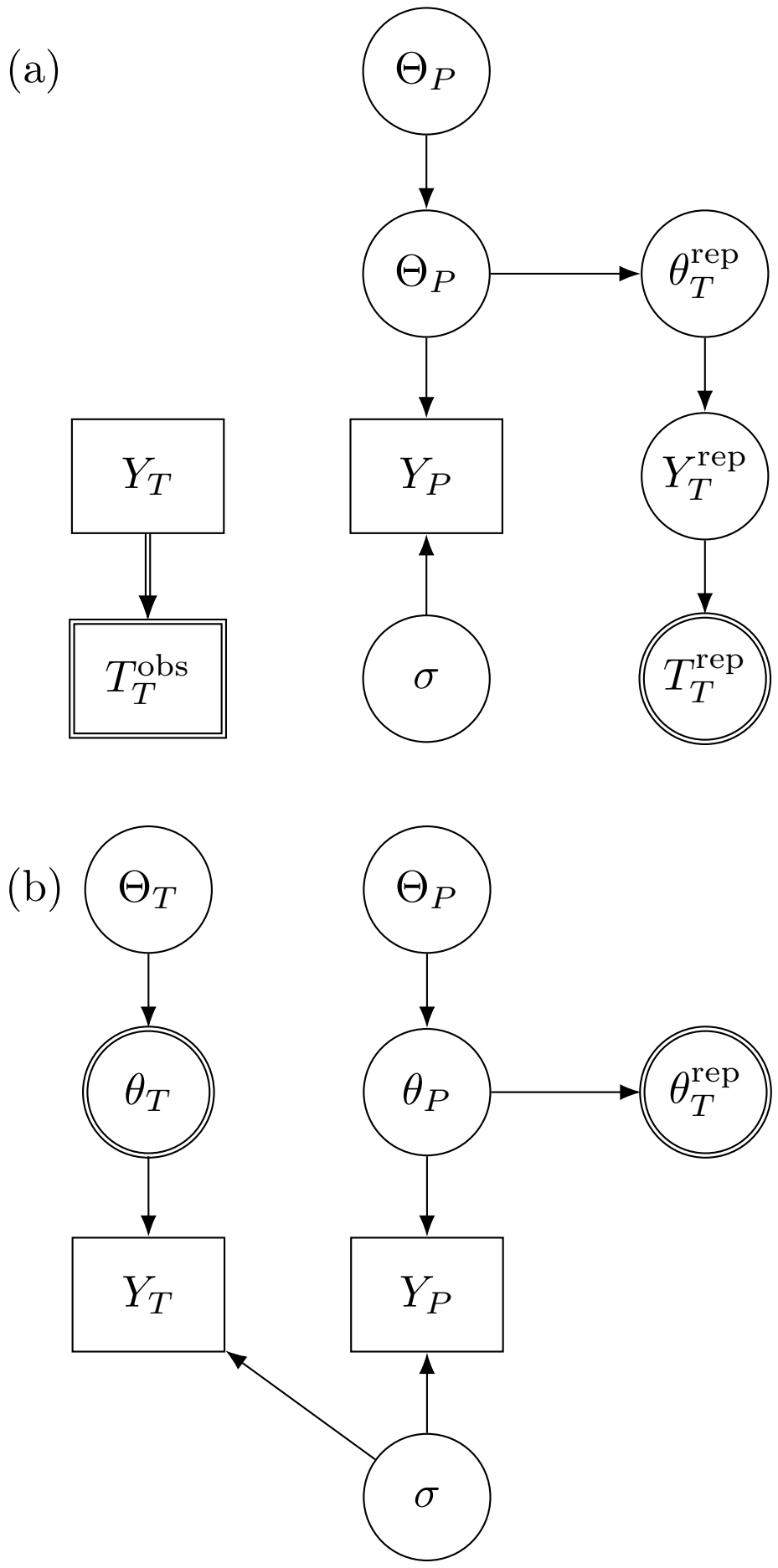

The Box predictive $p$-value and the conflict $p$-value are not tied to a
specific likelihood or conjugate prior form. Rather, they are \emph{general}
model-checking and testing constructions that can be applied to essentially any
Bayesian modeling framework used to compare treatment and control, including
models with hierarchical structure (e.g., site or subgroup effects, variance
components) and longitudinal structure (e.g., MMRM and other repeated-measures
models). To emphasize this generality, we represent both approaches using
directed acyclic graphical models (DAGS) (Figure~\ref{fig:ppp_conflict_dags}).

In these diagrams, hyperparameters $\Theta$ represent higher-level structure
that governs borrowing or exchangeability assumptions (for example, those
arising in hierarchical priors or meta-analytic components), while group-level
parameters $\theta_P$ and $\theta_T$ represent the primary placebo and treatment
quantities to be contrasted. The parameter $\sigma$ denotes nuisance parameters
that are not of direct inferential interest for the treatment comparison, but
are required for a complete likelihood specification (for example, residual
variance and correlation parameters in a longitudinal model).

A key distinction between the two approaches is \emph{where} the comparison is
made. The Box predictive $p$-value is a \emph{data-space} construction:
it compares an observed treatment statistic to its reference distribution under
the null predictive model implied by the control model. In contrast, the
conflict $p$-value is defined in \emph{parameter space}, as a posterior
probability about a treatment--control contrast. Consequently, the conflict
$p$-value typically requires explicit priors for treatment-group parameters,
which in confirmatory settings are often chosen to be weakly informative or
non-informative, whereas the control-group parameters may incorporate external
information through an informative prior. In confirmatory clinical trials with
moderate to large sample sizes, such non-informative priors are generally
expected to be dominated by the likelihood and therefore to have little impact
on the resulting conflict $p$-values; exceptions can arise in sparse-data
settings such as rare events, where prior assumptions can materially influence
posterior contrasts.

Figure~\ref{fig:ppp_conflict_dags} also highlights an important implementation
difference relevant in complex models: in the depicted conflict formulation, the
nuisance parameter $\sigma$ is shared across the treatment and control
submodels. This implies that the conflict approach does not yield a complete
graphical separation between the information used to learn nuisance components
and the information used to evaluate the treatment--control contrast. In
principle, this shared structure can induce a small dependence of the treatment
contrast on both arms through the posterior of $\sigma$. However, this influence
is typically expected to be limited in many practical settings and has been
discussed in the context of conflict checks and their interpretation
\citep{MarshallSpiegelhalter2007}.

The Box predictive $p$-value and the conflict $p$-value can both be viewed as approximately proper $p$-values under their respective null formulations. Consequently, they are not only useful as evidence measures against the null, but can also, at least in principle, be incorporated into multiplicity procedures that operate on $p$-values. This is particularly useful when informative borrowing is appropriate for only a subset of endpoints or analyses. In such settings, Bayesian-derived $p$-values from borrowing models can potentially be combined with conventional frequentist $p$-values within a common multiplicity framework, including gatekeeping or closed-testing procedures. This provides a practical route to using historical information where appropriate while maintaining a coherent overall testing strategy across multiple endpoints. Furthermore, because the conflict $p$-value is defined directly as a posterior probability for a treatment--control contrast, it aligns naturally with the style of reporting already common in Bayesian clinical trial analyses, where posterior probabilities often constitute the primary inferential summary.

\clearpage{}

\section{Illustrative application}\label{sec:illustration}

In the motivating hybrid randomized trial described in Section~\ref{sec:motivation}, the primary objective was to assess whether the treatment slows the rate of decline of the degenerative condition, relative to placebo. The primary endpoint was a measure of clinical function, measured longitudinally at three annual post-baseline visits during the three-year double-blind period of the randomized trial, and reported as a change from baseline. In this illustration, the external cohort also consists of individual-patient data, with the endpoint measured longitudinally at baseline and at the year-3 visit only.

\subsection{Simulated data}
Figure~\ref{fig:illustration-data} shows a representative simulated dataset: individual patient trajectories across the three annual visits for the randomized placebo arm, the randomized treatment arm, and the baseline-to-year-3 trajectories for the historical control cohort. Details on the simulation mechanism are described later in Section~\ref{sec:simulation-dgp}. Some incomplete follow-up was anticipated. In the simulated dataset, 50\% of patients within the RCT do not contribute data at the third annual visit, with missingness completely at random. The treatment arm (orange) exhibits a shallower decline than placebo (dark blue) at year 3.

\input{reports/illustration_data_fig}

\input{reports/illustration_design}

\subsection{MMRM specification}\label{sec:mmrm}
The planned analysis of this endpoint within the RCT was based on an MMRM, with the external data contributing formally to the analysis through an informative prior distribution on the year-3 change from baseline. The notation in previous sections is now extended to describe the model. Let $\mathbf Y_i = (Y_{i1}, Y_{i2}, Y_{i3})$ denote a vector of longitudinal outcomes for patient $i$ within the RCT, with $Y_{ij}$ representing the change from baseline at year $j$. A simple MMRM is

\begin{equation}\label{eq:mmrm}
\mathbf{Y}_{i} \mid \boldsymbol{\beta}, \boldsymbol{\Sigma} \sim \mathrm{N}(\mathbf X_i^\top \boldsymbol\beta, \boldsymbol{\Sigma}),
\end{equation}

where $\mathbf X_i$ includes the baseline measurement of the endpoint, baseline-by-visit interactions, as well as all treatment-by-visit interactions, i.e. indicators for all visits within each treatment group. Baseline values are centered prior to the construction of the design matrix and interactions. Thus the coefficient vector $\boldsymbol\beta$ includes terms $\mu_{P,j}$ and $\mu_{T,j}$ which are interpretable as marginal cell means for the change from baseline at visit $j$ under placebo and treatment, respectively. The $3\times 3$ covariance matrix $\boldsymbol\Sigma$ is assumed to be unstructured. The primary objective of the study is to test $H_0: \mu_{T,3} = \mu_{P,3}$ against the one-sided alternative at $\alpha = 0.025$.

\subsection{Historical control prior}
External information enters through a single informative prior on the placebo cell mean at the final year-3 visit, $\mu_{P,3}$. The external cohort's year-3 changes are regressed on their centered baseline values in order to derive a Normal prior on $\mu_{P,3}$. The estimated intercept $\hat a$ supplies the prior mean, and its estimated standard error $\mathrm{SE}(\hat a)$ the prior standard deviation:
\begin{equation}
\mu_{P,3} \;\sim\; \mbox{N}\!\left(\hat a,\; \mathrm{SE}(\hat a)^2\right).
\label{eq:prior}
\end{equation}
With the simulated external dataset of 50 patients, the resulting prior has $\hat a = -3.89$ and $\mathrm{SE}(\hat a) = 0.1$. This simple normal prior, which corresponds to full pooling of the external cohort, is used for illustration. The motivating trial used a robust meta-analytic-predictive prior \citep{Schmidli2014RobustMAP}, whose calibration properties were not separately evaluated here.

\subsection{Computation of $p$-values}\label{sec:illustration-methods}

\subsubsection{Frequentist, randomized-only inference (\texttt{Classical-MMRM})}\label{sec:classical-mmrm}
A traditional analysis which does not leverage the external information would test $H_0: \mu_{T,3} = \mu_{P,3}$ using a Frequentist estimate of the MMRM. The coefficient vector $\hat{\boldsymbol{\beta}}$ is estimated using restricted maximum likelihood, using the \texttt{mmrm} package in R. The contrast $\Delta = \mu_{T,3} - \mu_{P,3}$ is tested using a student-$t$ reference distribution with Satterthwaite degrees of freedom.

\subsubsection{Summary-level Bayesian inference (\texttt{Summary-Bayes})}\label{sec:summary-bayes}
A simple approach to Bayesian inference with the informative prior \eqref{eq:prior} tackles the problem in two stages. In the first, a randomized-only estimate $(\hat\mu_{P,3},\hat\mu_{T,3})$ of the group means is formed on the basis of the \texttt{Classical-MMRM} approach, with covariance estimated as $\mathbf S$. 

Bayesian inference proceeds in this simplified parameter space, under a working model
$$
\pi(\mu_{P,3} , \mu_{T,3} | \hat{\mu_{P,3}}, \hat{\mu_{T,3}}) \propto f( \hat{\mu_{P,3}}, \hat{\mu_{T,3}} | \mu_{P,3} , \mu_{T,3} ) \cdot \pi(\mu_{P,3}).
$$
An appeal of this approach is its analytical tractability, especially if a normal approximation is used for $f$ and if $\mathbf S$ is conditioned upon as an estimate of $\boldsymbol{\Sigma}$. In the illustration, we make these assumptions, allowing for conjugate posterior inference without MCMC (see Appendix~\ref{app:summary-bayes} for details). 

It should be noted, however, that this posterior is approximate only due to statistical insufficiency of $(\hat{\mu_{P,3}}, \hat{\mu_{T,3}}, \mathbf S)$ for the full parameter vector $(\boldsymbol{\beta}, \boldsymbol{\Sigma})$. 

\subsubsection{Full Bayesian inference (\texttt{Conflict-MMRM})}\label{sec:conflict-mmrm}
In this approach, one places priors on the full vector $(\boldsymbol{\beta}, \boldsymbol{\Sigma})$ of parameters in the MMRM model \eqref{eq:mmrm}. Apart from the informative prior $\pi(\mu_{P,3})$ described in \eqref{eq:prior}, other components of $\boldsymbol{\beta}$ are given weakly informative normal priors. The prior distribution of $\boldsymbol{\Sigma}$ is comprised of log-normal priors for the standard deviations, and an LKJ distributed correlation matrix. MCMC sampling is done with Stan via the \texttt{brms.mmrm} R package \cite{brmsmmrm}, which builds on \texttt{brms} \cite{burkner2017brms}. Because $\boldsymbol{\Sigma}$ is jointly estimated from both arms, the separation between the information defining the reference distribution and the information being tested is only approximate.

A conflict $p$-value is calculated as
$$
p = \Pr\left\{ \Delta \leq 0 \, | \, \mathbf Y, \mathbf X\right\},
$$
as illustrated in Figure~\ref{fig:illustration-conflict}.

\input{reports/illustration_conflict_fig}

\subsubsection{Box predictive $p$-value (\texttt{Box-MMRM})}\label{sec:box-mmrm}
A Bayesian MMRM is fit to the placebo arm only, so the treatment data play no part in the reference distribution. The model is \eqref{eq:mmrm}, but with treated patients removed, and the design matrix reduced accordingly to remove treatment indicators and associated interactions. The external data enter into the model as before, through an informative prior \eqref{eq:prior} on the placebo mean at year 3. MCMC is carried out with Stan via \texttt{brms.mmrm}. Replicate treatment-arm datasets are simulated under the posterior predictive distribution of this placebo-only model. Simulations are made for only the non-missing patient visits in the treatment arm. Together with the observed placebo outcome, each replicate of the treatment arm forms a null simulation of the complete RCT outcome, which is then analyzed with the same frequentist MMRM, and the Box $p$-value is the proportion of replicates where the $t$-test statistic for the marginal treatment arm means at year 3 is more extreme than the observed one. Figure~\ref{fig:illustration-box} illustrates implementation in the simulated study data.

\input{reports/illustration_box_fig}

\subsection{Comparison of computed $p$-values}
In this simulated dataset, the randomized only $p$-value does not reach nominal significance at one-sided $\alpha=0.025$, while all three Bayesian $p$-values do achieve this. Table~\ref{tab:illustration-pvalues} reports the $p$-values.

\input{reports/illustration_pvalues}

This reflects a reduction in variance from the incorporation of external evidence. The increased precision for estimating the treatment effect can be seen in Table~\ref{tab:illustration-estimates}. The three Bayesian $p$-values differ numerically on this single dataset (0.0095 to 0.0215). The larger $p$-value for \texttt{Conflict-MMRM} corresponds to its larger posterior standard error (0.122 versus 0.112 for \texttt{Summary-Bayes}), plausibly because it propagates uncertainty in the covariance matrix and the weakly informative priors on the remaining parameters, which the two-stage \texttt{Summary-Bayes} approximation does not; all three lead to the same decision at $\alpha=0.025$. A practical shortcoming of the Box predictive $p$-value method is that it is not accompanied by a natural accompanying point or interval estimate of the treatment effect. 

\input{reports/illustration_estimates}

\section{Simulation study}

\subsection{Simulation design}

\subsubsection{Aims}

In the motivating trial, Bayesian methods such as those shown in Table~\ref{tab:illustration-pvalues} were considered for testing the primary endpoint. Yet the trial had additional secondary objectives, and the Bayesian $p$-values were to be combined with classical $p$-values within a multiple testing procedure. To demonstrate the validity of the overall scheme, we must investigate the circumstances under which these $p$-values demonstrate frequentist-like calibration.

In this section, we present a simulation study to assess these null distributions under repeated simulation of trials like the illustration in Section~\ref{sec:illustration} .

\subsubsection{Data-generating mechanisms}\label{sec:simulation-dgp}

Longitudinal data are simulated in identical format to the illustrated trial in Section~\ref{sec:illustration}. Three data-generating mechanisms are studied to reflect different concepts of a "true null" scenario, with one additional scenario representing a non-null treatment effect.

\paragraph{Regime 1a (\texttt{Fixed-Null}).}
In this regime, a Frequentist null is adopted, entailing a fixed true data-generating process under which placebo and treatment data are identically distributed. All three data sources (historical cohort, trial placebo, trial treatment) have longitudinal outcomes drawn independently from:
\[
\mathbf{R}_{ji} \sim \mathrm{N}\left(  \boldsymbol{\mu}_j = \begin{pmatrix} 0 \\ -1 \\ -3 \\ -4 \end{pmatrix}, 
\boldsymbol{\Sigma}_j = \begin{pmatrix} 1 & 0.5 & 0.5 & 0.5 \\ 0.5 & 1 & 0.5 & 0.5  \\ 0.5 & 0.5 & 1 & 0.5 \\ 0.5 & 0.5 & 0.5 & 1 \end{pmatrix}\right).
\]
In the vector of outcomes, $\mathbf R_{ji}=(R_{ji0}, R_{ji1}, R_{ji2}, R_{ji3})$, the first represents a baseline measurement, and the latter three the post-baseline simulated outcomes. Hence we compute $Y_{jit}=R_{jit}-R_{ji0}$ to inform the vector of responses in the MMRM specification, while $R_{ji0}$ is used for baseline adjustment.

All three data sources, including the historical cohort, are regenerated independently in every simulation replicate, so that the informative prior \eqref{eq:prior} is re-derived from a new historical cohort each time.

As before, the sample sizes are $n_T = 150$, $n_P = 100$, and $n_{\text{HC}} = 50$ (historical cohort), and missingness is induced completely at random, such that 50\% of subjects lack follow-up data at the final visit. This mimics administrative censoring from staggered enrollment and variable follow-up duration.

\paragraph{Regime 1b (\texttt{Fixed-Alternative}).}
The alternative scenario modifies the treatment mean to $\boldsymbol{\mu}_T = (0,-0.9, -2.8, -3.6)$, inducing a treatment effect of 0.4 units at year 3, corresponding to 75-80\% power under a frequentist MMRM analysis with the trial data alone.

\paragraph{Regime 2 (\texttt{Prior-Predictive}).}
Data are generated directly from the prior predictive distribution of the MMRM, as described in Section~\ref{sec:mmrm}, under a fully weakly informative specification.

That is, $\boldsymbol{\beta}$ is simulated from an independent mean-zero normal prior distribution, under which placebo and treatment mean parameters are identically distributed a-priori, and $\boldsymbol{\Sigma}$ from an LKJ prior with concentration parameter 3. Then conditional on these simulated parameters, the data are generated from \eqref{eq:mmrm}. The two sources of placebo information were simulated from identical distributions.

\paragraph{Regime 3 (\texttt{Control-Conditional}).}
A single realization of placebo data (trial and historical) is generated under Regime~1 (null scenario) and held fixed. For each of the 10,000 simulation replicates, treatment outcomes are independently drawn from the posterior predictive distribution $p(\mathbf{y}_T \mid \mathbf{y}_P, H_0)$ of a Bayesian MMRM fitted to the fixed placebo data with the historical prior. This mechanism mimics the null regime under which the Box predictive $p$-value is calculated in the illustration Section~\ref{sec:box-mmrm}.

\subsubsection{Estimands}

The estimands in the simulation concern the sampling distribution of the $p$-values under replication in both null scenarios and the scenario in which a positive treatment is present. In the null scenarios, quantities of interest include rejection (Type-I error) rates at specific levels, e.g. $\alpha = 0.025$, means and standard deviations, or the empirical CDF of the p-values under replication, to evaluate its resemblance to a uniform CDF.

\subsubsection{Methods}

To each simulated dataset, we apply the four methods described in Section~\ref{sec:illustration-methods}. These are labelled \texttt{Classical-MMRM}, \texttt{Summary-Bayes}, \texttt{Conflict-MMRM}, and \texttt{Box-MMRM}.

\subsubsection{Performance measures}

Performance is assessed in terms of (i)~calibration: type-I error rate adherence to nominal level $\alpha = 0.025$, and more generally, the uniformity of $p$-values under the null, summarized through sample quantiles, and visually through plots of the empirical CDFs; and (ii)~efficiency: rejection rates for the alternative scenario in Regime 1b, at a one-sided $\alpha=0.025$ decision threshold.

\subsection{Simulation results}

Results are based on 10\,000 independent simulation replicates per simulation regime. In 13 of 160,000 analyses (0.008\%) the MCMC-based methods failed to return a $p$-value, in each case because the residual covariance contained undefined values. Failures were confined to \texttt{Box-MMRM} (11) and \texttt{Conflict-MMRM} (2); the frequentist and summary-level methods never failed. Affected replicates are excluded; the $n$ column of the tables below report the number of replicates analyzed in each cell.

The MCMC-based methods (\texttt{Conflict-MMRM} and \texttt{Box-MMRM}) were run in Stan via \texttt{brms.mmrm} with 2 chains of 2000 iterations each (with 1000 discarded for warm-up), giving 2000 post-warm-up posterior draws per fit. The Box $p$-value used all post-warm-up draws, i.e.\ $M=2000$ replicate treatment-arm datasets per simulated trial.

\begin{figure}[!ht]
    \centering
    \includegraphics[width=0.95\linewidth]{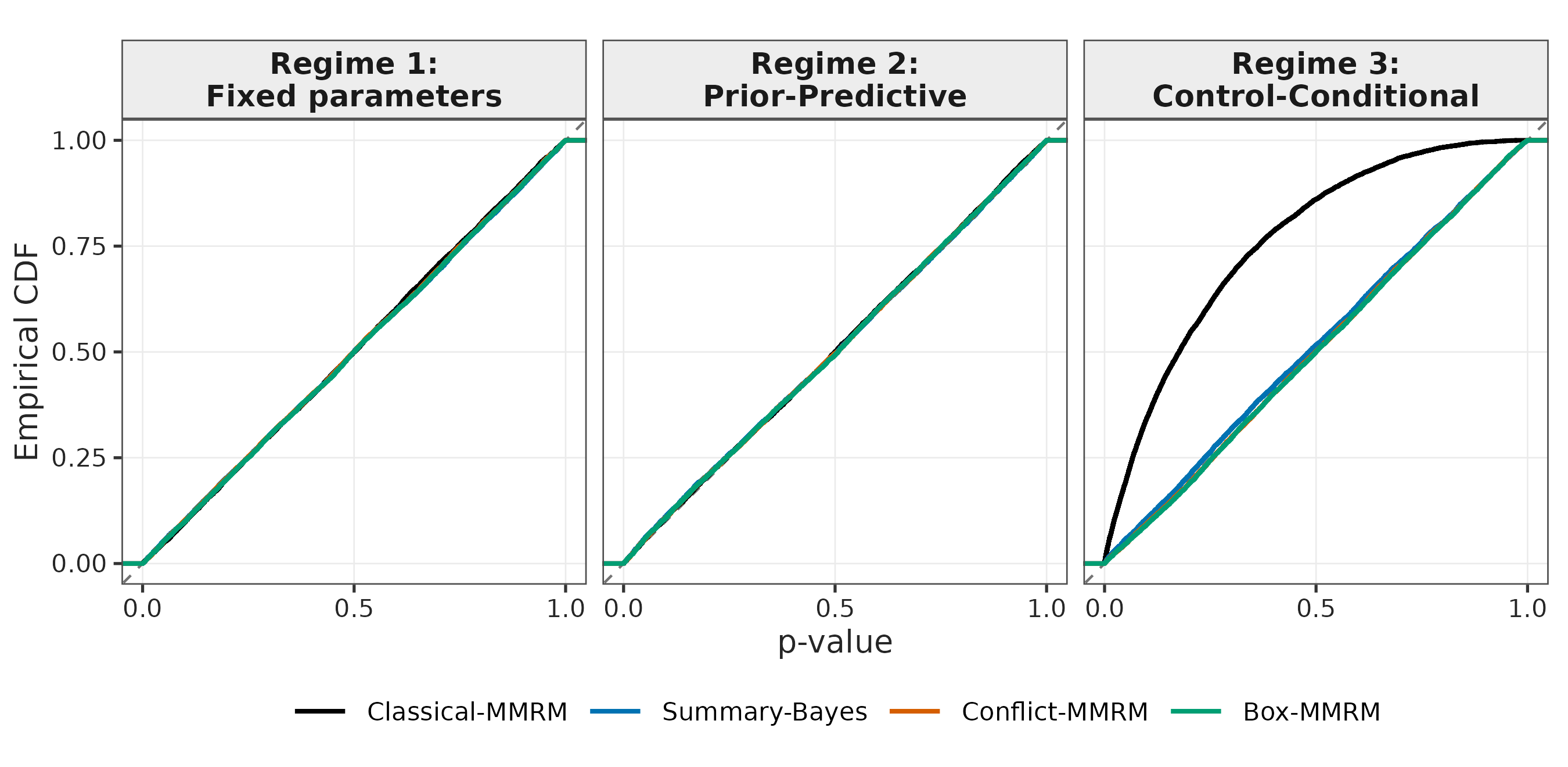}
    \caption{Empirical cumulative distribution functions of simulated $p$-values
    under $H_0$ for each illustration. A well-calibrated method follows the
    dashed diagonal ($U(0,1)$ CDF). Under Regime~3,
    \texttt{Classical-MMRM} is visibly shifted above the diagonal (anti-conservative: $p$-values are too small); this reflects the single fixed placebo realization used, and the direction of the shift would vary with that realization.}
    \label{fig:ecdf}
\end{figure}

\paragraph{Calibration.}
Table~\ref{tab:calibration-quantiles} reports the mean, variance, and selected sample quantiles of the simulated $p$-values under the null regimes for each method, alongside the theoretical $U(0,1)$ reference values.
Figure~\ref{fig:ecdf} shows the empirical CDFs of $p$-values under the null scenarios.

All three Bayesian $p$-values show good calibration under all three null regimes. \texttt{Classical-MMRM}, however, is miscalibrated in Regime~3: the median $p$-value is $0.176$ rather than $0.5$. This is expected. In Regime~3, the placebo data are a single fixed realization, and the null is defined by the Bayesian model: treatment data are drawn from the predictive distribution given that placebo data and the historical prior. \texttt{Classical-MMRM} is calibrated under repeated sampling of both arms from a common distribution. The direction of its miscalibration depends on the particular placebo realization that is held fixed. \texttt{Box-MMRM} is calibrated in Regime~3 by construction, as this regime coincides with its reference distribution.

\input{reports/calibration_quantiles}

\paragraph{Efficiency.}
Table~\ref{tab:power} reports type~I error rates and power under Regime~1 at $\alpha=0.025$. All methods have type~I error rates close to the nominal $2.5\%$, and the efficiency gains from incorporation of well-aligned external evidence is apparent in higher significance rates in the alternative scenario. Power for all three of the Bayesian testing strategies is increased by just over $10\%$ in this fixed alternative scenario. 

Similar trends are visible at other levels for $\alpha$, in Figure~\ref{fig:power}.

\input{reports/power_table}

\input{reports/power_bar_plot_fig}

\noindent
The simulation study supports four main conclusions. First, under several varieties of null data-generating processes, all methods produce approximately calibrated $p$-values. Notably, these null scenarios, though differing slightly, all entail equivalence in distribution of the two sources of control data. Performance under prior-data conflict, that is when the true control mean differs from the external-data prior, was not evaluated here, and is an important topic for future work. Second, efficiency gains are evident in the presence of a non-null treatment effect, in the form of higher rejection rates under the alternative. Third, the lack of complete separation in the \texttt{Conflict-MMRM} and \texttt{Summary-Bayes} methods does not result in a practical loss of interpretability of the Bayesian tail probabilities within a frequentist testing framework. Fourth, there is little separation between the three Bayesian testing strategies in this longitudinal setting.

\section{Discussion}

In the context of Bayesian analyses of randomized trials with hybrid control
borrowing, we have shown that both the conflict $p$-value and the Box predictive $p$-value can be approximately Uniform$(0,1)$ under a null
model defined by the joint Bayesian specification of the likelihood and the
placebo prior (including any borrowing structure). This calibration is
practically important: it implies that, when used with consistent one-sided or
two-sided definitions, these Bayesian-derived $p$-values can be embedded within
standard $p$-value--based multiple testing procedures (e.g., gatekeeping) in
settings where some endpoints are analyzed using frequentist hypothesis tests
and others use Bayesian borrowing.

In many practical settings the conflict $p$-value will be preferred. It aligns
directly with the posterior-probability summaries that are typically used for
Bayesian decision-making and that are emphasized in recent regulatory guidance,
and it can be implemented within a broad range of parametric models (including
hierarchical and longitudinal models such as MMRM). From a workflow perspective,
it also corresponds to the familiar practice of fitting a single final model
and reporting posterior probabilities for clinically meaningful contrasts.

The \texttt{Summary-Bayes} method described in Section~\ref{sec:summary-bayes} represents an approximate but computationally convenient approximation to the fully Bayesian conflict $p$-value. It conditions on an insufficient statistic from the frequentist MMRM and performs a conjugate posterior update under a normal approximation to the likelihood. The simulations suggest this approach retains good calibration, with generally similar performance across all scenarios. A practical advantage of this approach is that it avoids the need to specify vague prior distributions on parameters for which no external information is available, such as treatment arm parameters and baseline-interaction terms in the MMRM, and the unstructured cross-visit correlation matrix.

There are, however, settings in which the Box predictive approach may be
advantageous. One important example is the rare-event  setting. When information
is  limited, prior assumptions can dominate posterior inference. In such cases, basing inference on a predictive
reference distribution generated from the placebo model under the null can be
attractive, because it allows one to avoid placing a substantive prior on the
treatment effect while still leveraging external information for the control
arm. 

A further benefit of framing Bayesian decision rules through calibrated
$p$-values is that it yields an explicit notion of \emph{error control under the
null model}. This perspective builds on and generalizes the recent work \citep{Best2024BeyondTypeI}, extending it to  all Bayesian
models in which borrowing is applied to the placebo component while treatment
priors may be weakly informative. The arguments used to justify calibration in
this paper are also closely related to the simulation-based calibration (SBC)
literature, which uses simulation from a fully specified Bayesian model to
validate posterior summaries and computational algorithms \citep{CookGelmanRubin2006,TaltsEtAl2018SBC}. Here, analogous simulation logic is used to study whether
Bayesian-derived $p$-values behave as intended under the model-defined null.

Finally, it is important to emphasize that the error control demonstrated here
is defined with respect to the \emph{analysis prior} and likelihood specification
used to construct the null. Recent draft guidance \citep{FDA_Bayesian_Draft_2026} suggests that operating
characteristics should also be explored under a range of \emph{design priors},
reflecting plausible departures from the analysis assumptions and uncertainty
about the degree of prior--data agreement. Evaluating performance under these
alternative generative scenarios is valuable not only for quantifying robustness
but also because it can motivate refinements to the analysis prior (e.g.,
increased robustness to conflict) during the design
stage.

\appendix
\section{Proof of equivalence in the normal-known-variance case}
\label{app:normal-equivalence}

We derive the equivalence $p_{\mathrm{conflict}} = p_{\mathrm{ppp}}$ under the
normal-known-variance model stated in Section~\ref{sec:conflict}.

\paragraph{Setup.}
Let $Y_{Pi} \mid \theta_P \overset{\mathrm{iid}}{\sim}
\mathrm{N}(\theta_P,\sigma^2)$, $i=1,\ldots,n_P$, and
$Y_{Ti} \mid \theta_T \overset{\mathrm{iid}}{\sim}
\mathrm{N}(\theta_T,\sigma^2)$, $i=1,\ldots,n_T$, with $\sigma^2$ known.
Suppose the informative prior for the placebo parameter is
\[
\theta_P \sim \mathrm{N}(\mu_0,\,\tau_0^2),
\]
and the treatment parameter receives an improper flat (non-informative) prior,
$\pi(\theta_T) \propto 1$.

\paragraph{Step 1: Posterior for $\theta_P$.}
By standard conjugacy,
\[
\theta_P \mid Y_P \sim \mathrm{N}(\mu_P^*,\,v_P^*),
\]
where
\[
v_P^* = \left(\frac{1}{\tau_0^2} + \frac{n_P}{\sigma^2}\right)^{-1},
\qquad
\mu_P^* = v_P^*\!\left(\frac{\mu_0}{\tau_0^2} + \frac{n_P\bar{Y}_P}{\sigma^2}\right).
\]

\paragraph{Step 2: Predictive distribution for $\bar{Y}_T$ under $H_0$.}
Under $H_0\colon \theta_T = \theta_P$, the predictive distribution for the
treatment-arm sample mean is obtained by integrating over the placebo posterior:
\[
\bar{Y}_T^{\mathrm{rep}} \mid Y_P, H_0 \sim
\mathrm{N}\!\left(\mu_P^*,\ v_P^* + \frac{\sigma^2}{n_T}\right).
\]
Define $V_{\mathrm{ppp}} = v_P^* + \sigma^2/n_T$. The one-sided predictive
$p$-value (for larger values favouring treatment) is
\[
p_{\mathrm{ppp}}
= \Pr\!\left(\bar{Y}_T^{\mathrm{rep}} \ge \bar{Y}_T^{\mathrm{obs}} \mid Y_P, H_0\right)
= \Phi\!\left(-\frac{\bar{Y}_T^{\mathrm{obs}} - \mu_P^*}{\sqrt{V_{\mathrm{ppp}}}}\right).
\]

\paragraph{Step 3: Posterior for the contrast $\Delta = \theta_T - \theta_P$.}
Under the flat prior $\pi(\theta_T) \propto 1$, the posterior for $\theta_T$ is
\[
\theta_T \mid Y_T \sim \mathrm{N}\!\left(\bar{Y}_T,\,\frac{\sigma^2}{n_T}\right).
\]
Since $\theta_P \mid Y_P$ and $\theta_T \mid Y_T$ are independent (the arms are
conditionally independent given their parameters), the posterior for the contrast
is
\[
\Delta \mid Y_P, Y_T \sim
\mathrm{N}\!\left(\bar{Y}_T - \mu_P^*,\ v_P^* + \frac{\sigma^2}{n_T}\right).
\]
The conflict $p$-value is therefore
\[
p_{\mathrm{conflict}}
= \Pr(\Delta \le 0 \mid Y_P, Y_T)
= \Phi\!\left(-\frac{\bar{Y}_T - \mu_P^*}{\sqrt{v_P^* + \sigma^2/n_T}}\right).
\]

\paragraph{Step 4: Equivalence.}
Comparing the expressions in Steps~2 and~3, the arguments of $\Phi$ are
identical:
\[
-\frac{\bar{Y}_T^{\mathrm{obs}} - \mu_P^*}{\sqrt{V_{\mathrm{ppp}}}}
=
-\frac{\bar{Y}_T - \mu_P^*}{\sqrt{v_P^* + \sigma^2/n_T}},
\]
and therefore $p_{\mathrm{conflict}} = p_{\mathrm{ppp}}$, establishing the
equivalence. \hfill$\square$

\section{Approximate posterior for the MMRM using conjugacy via insufficient statistics}
\label{app:summary-bayes}

This appendix sets out the two-stage posterior used by \texttt{Summary-Bayes} in Section~\ref{sec:summary-bayes}. The point of the construction is that, once the year-3 marginal means are summarised by a normal working likelihood, the informative prior \eqref{eq:prior} is conjugate and the entire posterior is available in closed form, with no MCMC.

\paragraph{Stage one: what the frequentist fit supplies.}
Write the two year-3 cell means as $\boldsymbol\mu = (\mu_{T,3},\,\mu_{P,3})^\top$. Fitting \eqref{eq:mmrm} by REML and forming least-squares means at the common reference baseline yields an estimate $\hat{\boldsymbol\mu}=(\hat\mu_{T,3},\,\hat\mu_{P,3})^\top$
together with its estimated covariance
\[
\mathbf S
=
\begin{pmatrix}
s_T^2 & s_{TP}\\
s_{TP} & s_P^2
\end{pmatrix}.
\]
The off-diagonal term is generally non-zero, because the two arms share the baseline coefficients and the covariance parameters $\boldsymbol{\Sigma}$.

\paragraph{Stage two: the working model.}
Treating $\mathbf S$ as known and adopting a normal approximation to the sampling distribution of $\hat{\boldsymbol\mu}$ gives the working likelihood
\[
\hat{\boldsymbol\mu} \mid \boldsymbol\mu \;\sim\; \mathrm{N}(\boldsymbol\mu,\,\mathbf S).
\]
External information enters only through the placebo cell mean, so we take the prior \eqref{eq:prior} on $\mu_{P,3}$, writing $\tau = \mathrm{SE}(\hat a)$ for brevity, and a flat prior on the treatment cell mean:
\[
\mu_{P,3} \sim \mathrm{N}(\hat a,\,\tau^{2}),
\qquad
\pi(\mu_{T,3}) \propto 1 .
\]

\paragraph{Posterior.}
Both factors are Gaussian in $\boldsymbol\mu$, so the posterior is bivariate normal, $\boldsymbol\mu \mid \hat{\boldsymbol\mu} \sim \mathrm{N}(\mathbf m, \mathbf V)$, with precision obtained by addition,
\[
\mathbf V^{-1} \;=\; \mathbf S^{-1} + \tau^{-2}\mathbf e_2\mathbf e_2^\top,
\qquad
\mathbf m \;=\; \mathbf V\!\left(\mathbf S^{-1}\hat{\boldsymbol\mu}
+ \tau^{-2}\hat a\,\mathbf e_2\right),
\]
where $\mathbf e_2 = (0,1)^\top$ selects the placebo component. Thus borrowing increases precision and reduces posterior uncertainty. The size of the reduction is governed by $\tau^2$ relative to $s_P^2$. 

\paragraph{The treatment contrast.}
With $\mathbf c = (1,-1)^\top$ so that $\Delta = \mathbf c^\top\boldsymbol\mu$,
the posterior for the contrast is univariate normal,
\[
\Delta \mid \hat{\boldsymbol\mu}
\;\sim\;
\mathrm{N}\!\left(m_T - m_P,\; s_\Delta^{2}\right),
\]
and applying $\mathbf c^\top\mathbf V\,\mathbf c$ gives the variance as the randomized-only variance less an explicit borrowing term,
\begin{equation}
s_\Delta^{2}
\;=\;
\underbrace{s_T^{2}+s_P^{2}-2s_{TP}}_{\text{\texttt{Classical-MMRM}}}
\;-\;
\frac{\left(s_P^{2}-s_{TP}\right)^{2}}{\tau^{2}+s_P^{2}} .
\label{eq:contrast-var}
\end{equation}
The conflict $p$-value of Section~\ref{sec:summary-bayes} is then simply the normal tail probability
\[
p \;=\; \Pr\!\left(\Delta \le 0 \mid \hat{\boldsymbol\mu}\right)
\;=\; \Phi\!\left(-\frac{m_T-m_P}{s_\Delta}\right),
\]
together with any posterior interval for $\Delta$ that may be wanted alongside it; the estimates reported in Table~\ref{tab:illustration-estimates} are obtained this way.

\clearpage{}
\bibliographystyle{unsrt}
\bibliography{conflict}

\end{document}

%% file: reports/illustration_data_fig.tex
\begin{figure}[!ht]
    \centering
    \includegraphics[width=\linewidth]{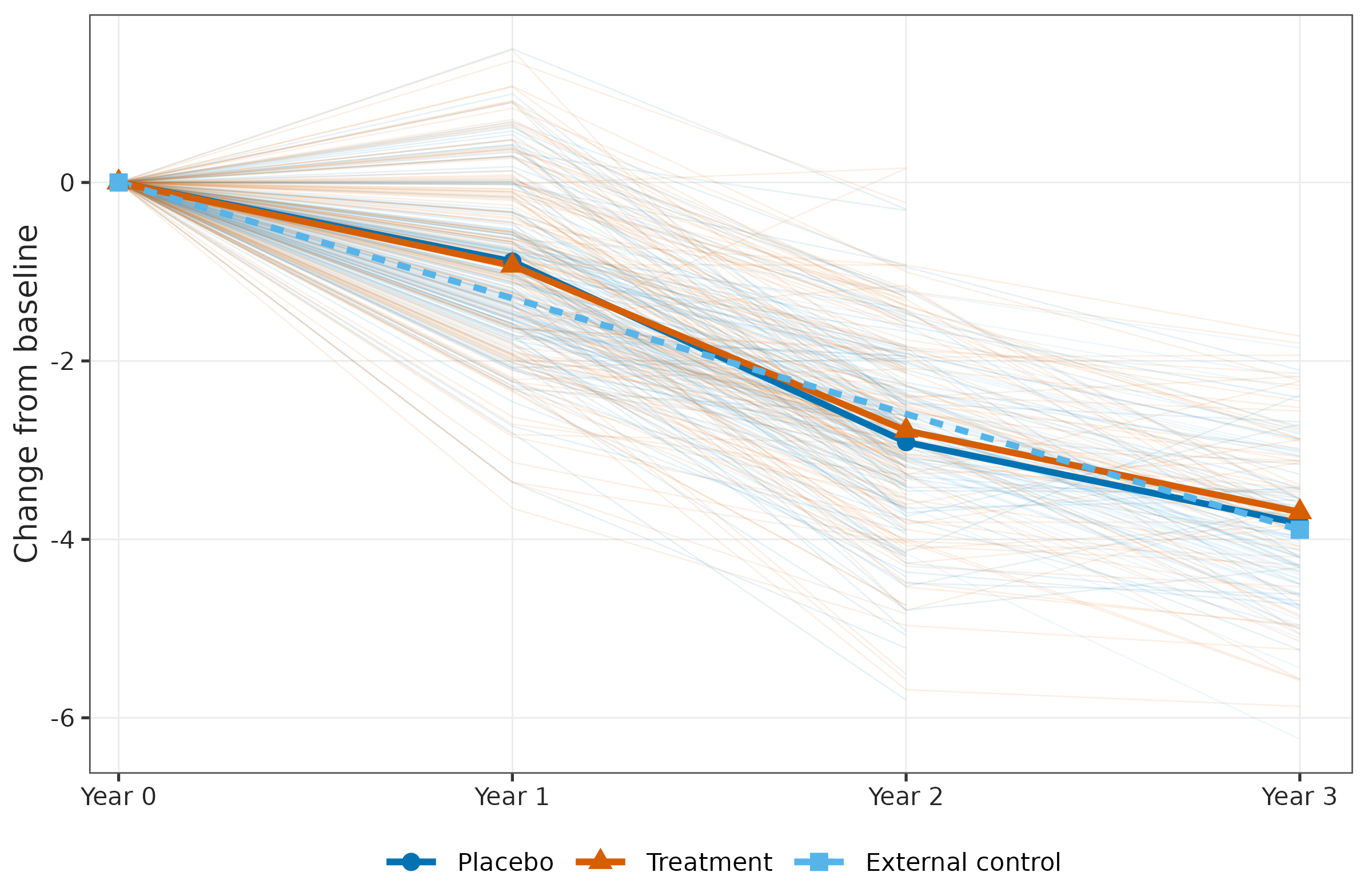}
    \caption{Individual trajectories and arm means for the illustrative dataset. The external control cohort is observed at baseline and year~3 only. Thinning of the randomised arms at year~3 reflects the approximately 50\% dropout. Summary statistics are given in Table~\ref{tab:illustration-design}.}
    \label{fig:illustration-data}
\end{figure}

%% file: reports/illustration_design.tex
\begin{table}[!ht]
\centering
\caption{Structure of the illustrative dataset: one simulated trial under the alternative scenario. Baseline and change from baseline are reported as mean (SD); $n$ obs.\ is the number of patients contributing at each visit.}
\label{tab:illustration-design}
\small
\setlength{\tabcolsep}{5pt}
\begin{tabular}{@{}lrrlrr@{}}
\toprule
\textbf{Cohort} & $n$ & \textbf{Baseline} & \textbf{Visit} & $n$ obs. & \textbf{Change} \\
\midrule
External control & 50 & 0.01 (1.00) & Year 3 & 50 & -3.89 (0.89) \\
\midrule
\multirow{3}{*}{RCT placebo} & \multirow{3}{*}{100} & \multirow{3}{*}{-0.18 (0.93)} & Year 1 & 100 & -0.89 (0.94) \\
 & &  & Year 2 & 100 & -2.91 (1.08) \\
 & &  & Year 3 & 42 & -3.82 (0.76) \\
\midrule
\multirow{3}{*}{RCT treatment} & \multirow{3}{*}{150} & \multirow{3}{*}{0.08 (0.97)} & Year 1 & 150 & -0.93 (1.03) \\
 & &  & Year 2 & 150 & -2.78 (1.09) \\
 & &  & Year 3 & 74 & -3.69 (0.96) \\
\bottomrule
\end{tabular}
\end{table}

%% file: reports/illustration_conflict_fig.tex
\begin{figure}[!ht]
    \centering
    \includegraphics[width=0.85\linewidth]{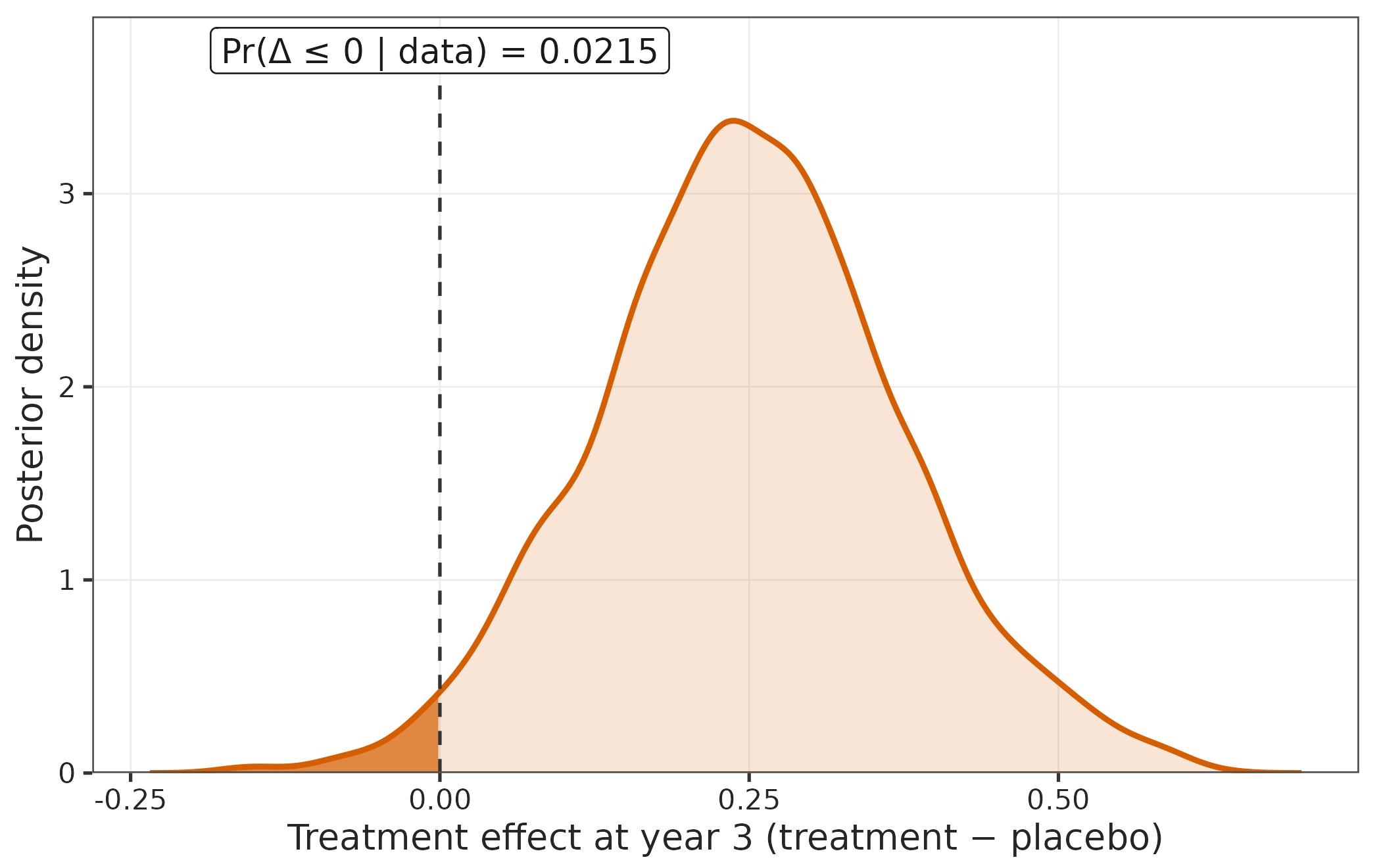}
    \caption{\texttt{Conflict-MMRM} on the illustrative dataset: the posterior for the year-3 treatment effect under the informative external-control prior. The $p$-value is the shaded posterior mass at or below zero.}
    \label{fig:illustration-conflict}
\end{figure}

%% file: reports/illustration_box_fig.tex
\begin{figure}[!ht]
    \centering
    \includegraphics[width=0.85\linewidth]{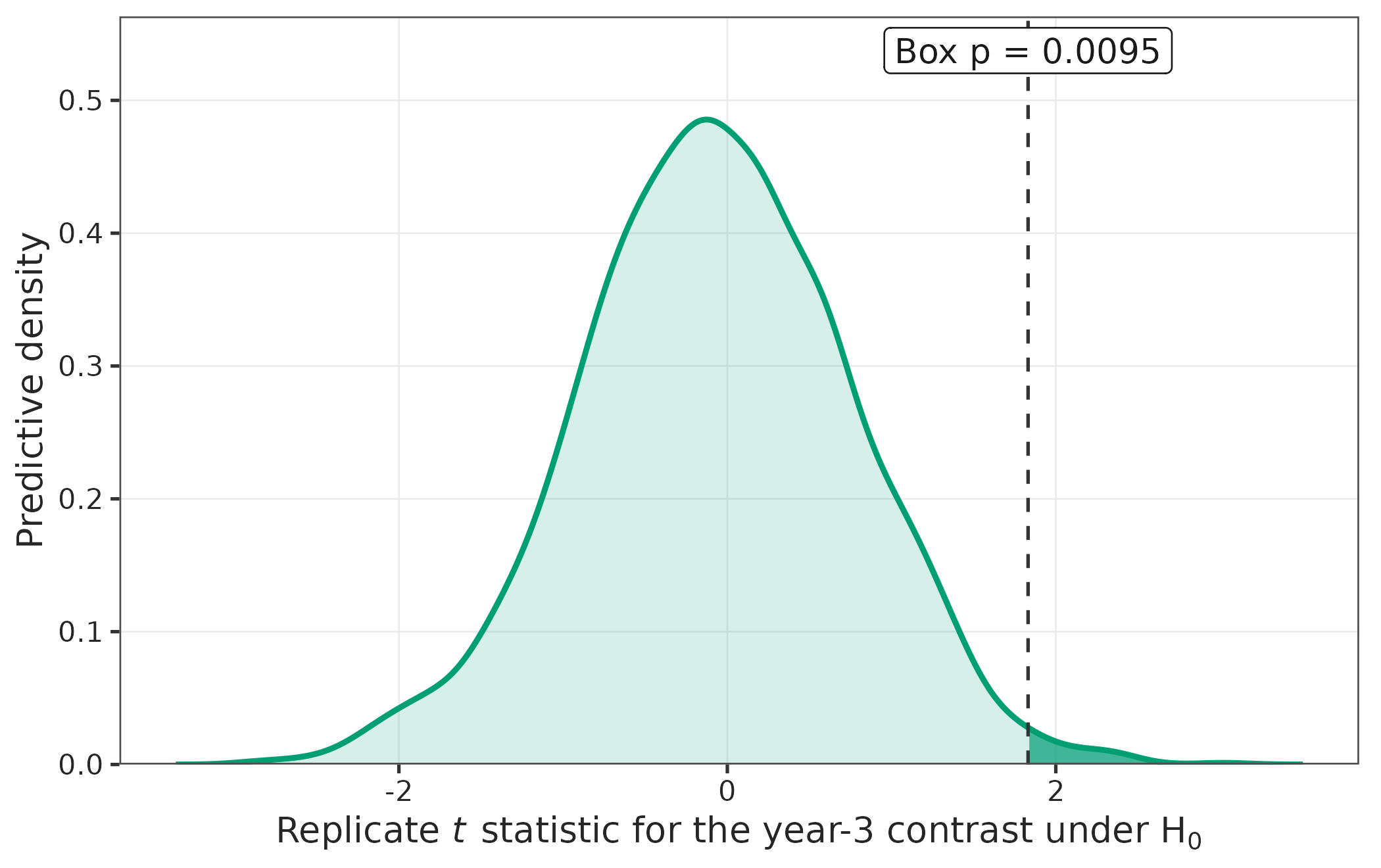}
    \caption{\texttt{Box-MMRM} on the illustrative dataset: the prior predictive distribution of the year-3 $t$ statistic under $H_0\colon \mu_{T,3} = \mu_{P,3}$, generated from the placebo-only posterior. The dashed line is the observed $t$ statistic and the $p$-value is the shaded predictive mass beyond it.}
    \label{fig:illustration-box}
\end{figure}

%% file: reports/illustration_pvalues.tex
\begin{table}[!ht]
\centering
\caption{One-sided $p$-values from the four methods applied to the illustrative dataset (nominal $\alpha = 0.025$).}
\label{tab:illustration-pvalues}
\small
\setlength{\tabcolsep}{4pt}
\begin{tabularx}{\linewidth}{@{}l>{\hsize=0.92\hsize\raggedright\arraybackslash}X>{\hsize=0.86\hsize\raggedright\arraybackslash}X>{\hsize=1.22\hsize\raggedright\arraybackslash}Xr@{}}
\toprule
\textbf{Method} & \textbf{Borrowing} & \textbf{Separation} & \textbf{Test statistic} & $p$ \\
\midrule
\texttt{Box{-}MMRM} & Informative prior, MCMC & Complete & Predictive tail of \mbox{$T_{\mathrm{Classical}}$} & 0.0095 \\
\texttt{Conflict{-}MMRM} & Informative prior, MCMC & Approximate, shared $\Sigma$ & \mbox{$\Pr(\Delta \le 0)$}, MCMC posterior & 0.0215 \\
\texttt{Summary{-}Bayes} & Two-stage conjugate & Approximate & \mbox{$\Pr(\Delta \le 0)$}, conjugate posterior & 0.0117 \\
\texttt{Classical{-}MMRM} & None & Not applicable & $t$ tail of \mbox{$\hat\Delta/\mathrm{SE}$} & 0.0347 \\
\bottomrule
\end{tabularx}
\end{table}

%% file: reports/illustration_estimates.tex
\begin{table}[!ht]
\centering
\caption{Treatment-effect estimates at the final visit for the illustrative dataset. \texttt{Box{-}MMRM} is a predictive check and yields no parameter estimate, so it is absent by construction.}
\label{tab:illustration-estimates}
\small
\setlength{\tabcolsep}{5pt}
\begin{tabular}{@{}lrrll@{}}
\toprule
\textbf{Method} & \textbf{Estimate} & \textbf{SE} & \textbf{95\% interval} & \textbf{Type} \\
\midrule
\texttt{Classical{-}MMRM} & 0.253 & 0.138 & [-0.020, 0.526] & 95\% confidence \\
\texttt{Summary{-}Bayes} & 0.253 & 0.112 & [0.034, 0.472] & 95\% credible \\
\texttt{Conflict{-}MMRM} & 0.250 & 0.122 & [0.015, 0.502] & 95\% credible \\
\bottomrule
\end{tabular}
\end{table}

%% file: reports/calibration_quantiles.tex
\begin{table}[!ht]
\centering
\caption{Sample quantiles of simulated $p$-values under $H_0$}
\label{tab:calibration-quantiles}
\small
\setlength{\tabcolsep}{4pt}
\begin{tabular}{@{}llrrrrrr@{}}
\toprule
\textbf{Regime} & \textbf{Method} & $n$ & $q_{.025}$ & $q_{.250}$ & $q_{.500}$ & $q_{.750}$ & $q_{.975}$ \\
\midrule
\multirow{4}{*}{\shortstack[l]{Regime 1:\\ Fixed parameters}} & \texttt{Classical{-}MMRM} & 10,000 & 0.025 & 0.248 & 0.501 & 0.745 & 0.974 \\
 & \texttt{Summary{-}Bayes} & 10,000 & 0.024 & 0.249 & 0.499 & 0.753 & 0.978 \\
 & \texttt{Conflict{-}MMRM} & 9,999 & 0.025 & 0.248 & 0.500 & 0.750 & 0.976 \\
 & \texttt{Box{-}MMRM} & 9,997 & 0.024 & 0.249 & 0.500 & 0.753 & 0.976 \\
\midrule
\multirow{4}{*}{\shortstack[l]{Regime 2:\\ Prior-Predictive}} & \texttt{Classical{-}MMRM} & 10,000 & 0.023 & 0.243 & 0.500 & 0.754 & 0.973 \\
 & \texttt{Summary{-}Bayes} & 10,000 & 0.022 & 0.242 & 0.505 & 0.755 & 0.977 \\
 & \texttt{Conflict{-}MMRM} & 10,000 & 0.022 & 0.243 & 0.505 & 0.753 & 0.977 \\
 & \texttt{Box{-}MMRM} & 9,996 & 0.024 & 0.242 & 0.507 & 0.752 & 0.977 \\
\midrule
\multirow{4}{*}{\shortstack[l]{Regime 3:\\ Control-Conditional}} & \texttt{Classical{-}MMRM} & 10,000 & 0.004 & 0.066 & 0.176 & 0.362 & 0.761 \\
 & \texttt{Summary{-}Bayes} & 10,000 & 0.019 & 0.236 & 0.483 & 0.740 & 0.971 \\
 & \texttt{Conflict{-}MMRM} & 9,999 & 0.025 & 0.256 & 0.499 & 0.747 & 0.971 \\
 & \texttt{Box{-}MMRM} & 9,997 & 0.025 & 0.255 & 0.500 & 0.746 & 0.971 \\
\midrule
\multicolumn{2}{l}{\textit{Reference $U(0,1)$}} & --- & 0.025 & 0.250 & 0.500 & 0.750 & 0.975 \\
\bottomrule
\end{tabular}
\end{table}

%% file: reports/power_table.tex
\begin{table}[!ht]
\centering
\caption{Rejection rates at $\alpha = 0.025$ (one-sided) --- Regime~1 (fixed parameters). Rates and interval limits are percentages; intervals are 95\% confidence intervals accounting for Monte Carlo error.}
\label{tab:power}
\small
\setlength{\tabcolsep}{4pt}
\begin{tabular}{@{}lrrrrrr@{}}
\toprule
 & \multicolumn{3}{c}{\textbf{Type~I error ($H_0$)}} & \multicolumn{3}{c}{\textbf{Power ($H_1$)}} \\
\cmidrule(lr){2-4} \cmidrule(lr){5-7}
\textbf{Method} & $n$ & Rate & 95\% CI & $n$ & Rate & 95\% CI \\
\midrule
\texttt{Classical{-}MMRM} & 10,000 & 2.50 & [2.21, 2.82] & 10,000 & 74.61 & [73.75, 75.45] \\
\texttt{Summary{-}Bayes} & 10,000 & 2.69 & [2.39, 3.03] & 10,000 & 87.46 & [86.80, 88.09] \\
\texttt{Conflict{-}MMRM} & 9,999 & 2.56 & [2.27, 2.89] & 10,000 & 87.27 & [86.60, 87.91] \\
\texttt{Box{-}MMRM} & 9,997 & 2.60 & [2.31, 2.93] & 9,999 & 86.77 & [86.09, 87.42] \\
\midrule
\textit{Nominal} & & 2.50 & & & & \\
\bottomrule
\end{tabular}
\end{table}

%% file: reports/power_bar_plot_fig.tex
\begin{figure}[!ht]
    \centering
    \includegraphics[width=\linewidth]{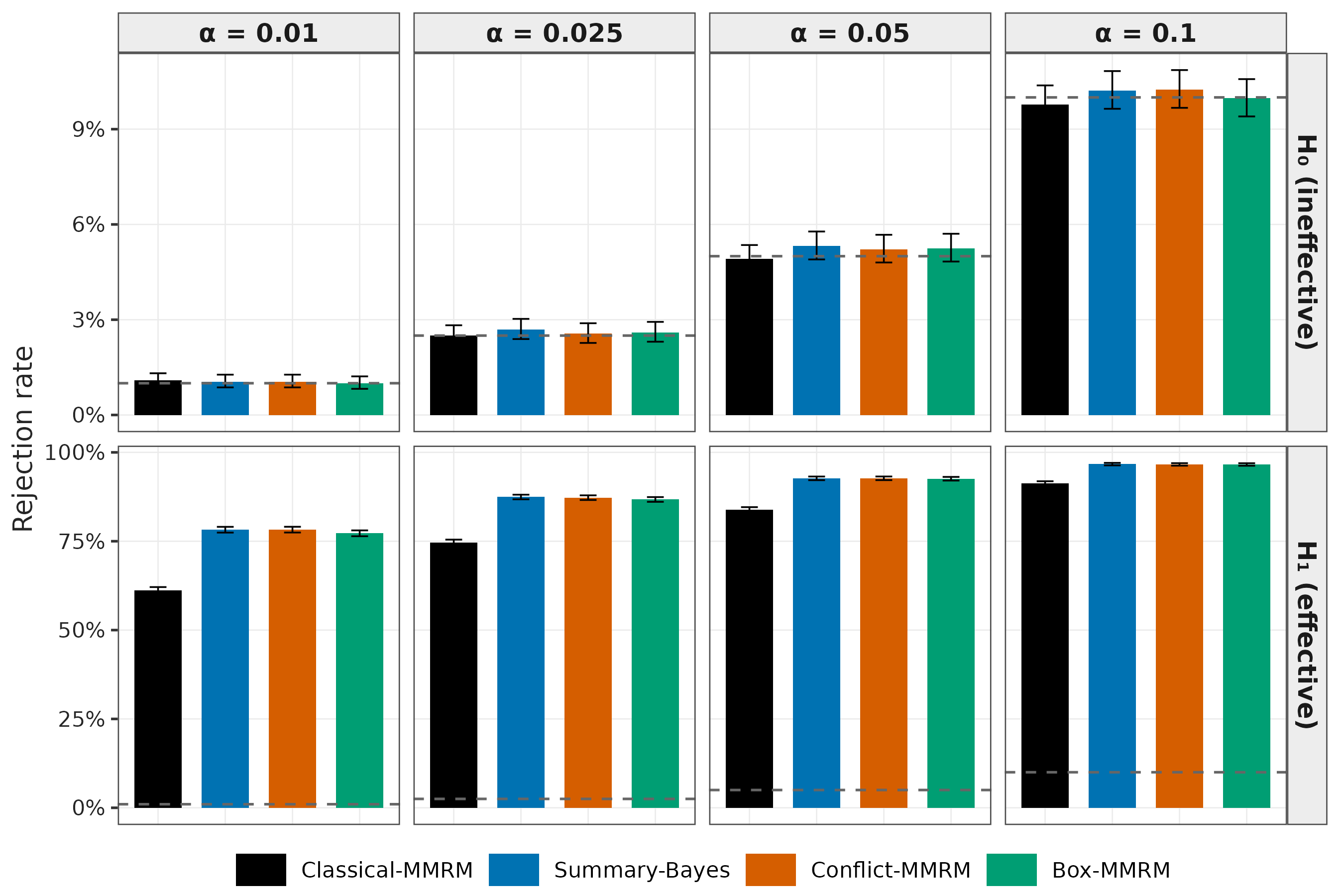}
    \caption{Rejection rates under Regime~1 at four nominal levels $\alpha \in \{0.01, 0.025, 0.05, 0.10\}$. Top row: type~I error under \texttt{Fixed-Null}; bottom row: power under \texttt{Fixed-Alternative}. Dashed horizontal lines mark the nominal level and error bars are 95\% intervals accounting for Monte Carlo error.}
    \label{fig:power}
\end{figure}